\documentclass[aps,pra,twoside,twocolumn,10pt]{revtex4-1}
\usepackage[colorlinks=true, citecolor=blue, urlcolor=blue ]{hyperref}
\usepackage{epsfig,newlfont,amssymb,amsfonts,amsmath,bm,subfigure,palatino,mathtools,amsthm,braket,soul,enumitem,color,graphics,graphicx,times,physics}
\usepackage[normalem]{ulem}
\usepackage{xcolor}

\begin{document}
\title{A note on  pure and mixed maximal genuine multipartite entangled states}

\author{Aditi Sen(De)}
\affiliation{
Harish-Chandra Research Institute, HBNI, Chhatnag Road, Jhunsi, Allahabad 211 019, India\\
Homi Bhabha National Institute, Training School Complex, Anushakti Nagar, Mumbai 400 094, India}

\begin{abstract}
We find the conditions under which multipartite pure states can achieve maximal genuine multipartite entanglement, quantified by the generalized geometric measure (GGM), for an arbitrary number of parties in arbitrary and equal local dimensions. We also prove that there exist mixed states for arbitrary number of parties that can achieve maximal  GGM, although the construction is not unique. Moreover, we observe that in our construction, the mixed state with maximal  GGM  has one of the local dimensions  higher than the rest. We further prove that the mixed state has maximal GGM if and only if every pure state in its support has maximal GGM.


\end{abstract}
\maketitle

\section{Introduction}
\label{sec:intro}

Entangled states~\cite{Horodecki2009}  are useful for varied quantum information processing tasks, ranging from quantum communication protocols~\cite{bennett1992, bennett1993, ekert1991} to quantum sensors~\cite{sensingRMP17}. Although all the initial proposals use the bipartite entangled states,  the significance of multipartite entanglement~\cite{Horodecki2009, das2016} has also been established for quantum information protocols including quantum secret sharing~\cite{hillery1999}, multipartite quantum communication involving several senders and receivers~\cite{brus2004,bruss2006, das2015}, quantum metrology~\cite{toth2012},  one-way quantum computation~\cite{Rausendorf2001} and for detecting quantum phase transition in many-body systems~\cite{wei2005_a,Anindya14}. Moreover, multipartite entangled states can be prepared in laboratories in several physical platforms including photons~\cite{Thomas2022,18qubitexpphotons}, trapped ions~\cite{trappedionGHZ, trappedion32qubits}, and superconducting qubits~\cite{12qubitGMEsuperconduc}.

Towards developing the resource theory~\cite{horodecki00limits,Chitambar19} of entanglement, bipartite or genuine multipartite entanglement measures typically should satisfy some desirable properties -- it should be zero if and only if the states are separable or biseparable and it does not increase on average under local operations and classical communication (free operations).
In the case of pure bipartite states, von-Neumann entropy of the reduced density matrix quantifies the entanglement content of the pure state uniquely even in the asymptotic sense~\cite{bennett1996}. Once the entanglement for the pure states are characterized, entanglement of any arbitrary density matrix can be  quantified by convex roof extension, i.e. by minimizing the entanglement of the pure state decomposition of the density matrix~\cite{Wootters98}. In the case of multiparty systems, such uniqueness does not hold even for  pure states. From different perspectives, several multipartite entanglement measures for pure states were introduced. Prominent ones are the geometric measure of entanglement~\cite{wei2003, blasone2008,aditi2010}, genuine multipartite concurrence~\cite{Magenuineconcurrence,Eberly12multipartiteconcurrence}, localizable multipartite entanglement ~\cite{LGGM17}, monogamy-based or bipartite entanglement-based  measures~\cite{MeyerWallach,Dhar2017} and partial separability-based measures~\cite{Szalay15}. 

In the case of bipartite states, it is known that both pure and mixed states can have maximal entanglement~ \cite{Li12}. It will be interesting to explore whether this is also the case for multipartite states. We identify multipartite mixed states that can have maximal genuine multipartite entanglement content, measured by generalized geometric measure (GGM) ~\cite{aditi2010} as in the case of pure states. Moreover, we find that GGM of a pure \(N\)-qudit state attains its maximal value only when  all its single-site density matrices are maximally mixed. This condition is necessary and sufficient for three-qudit states.

\section{Conditions on pure states having maximal GGM}
\label{sec:maxGGM}

A pure state \(|\psi_N\rangle\) is said to be genuinely multipartite entangled 
when it is not separable in any bipartition. It can be quantified in several ways. We concentrate here  
on a genuine multipartite entanglement measure based on the geometry of a multipartite quantum state, namely the generalized geometric measure GGM.  For an arbitrary $N$-party pure  quantum state, $|\psi_{ N}\rangle$, it is defined as \cite{wei2003,blasone2008, Weimax, aditi2010}
\begin{equation}
\label{Eq:GGM}
{\cal G}(|\psi_{ N}\rangle) = 1 - \max_{|\chi\rangle } |\langle \chi |\psi_{N}\rangle|^2,
\end{equation}
where the maximization is taken over 
 all pure states $\ket{\chi}$ that are not genuinely $N$-party entangled. It can be shown that \cite{aditi2010},
  ${\cal G}(|\psi_{ N}\rangle)$  reduces to 
 \begin{equation}
     {\cal G}(|\psi_{ N}\rangle) = 1 - \max\{\lambda^2_{\mathcal{A:B}}|\mathcal{A} \cup \mathcal{B} = \{1,2,\ldots, N\}, \mathcal{A}\cap \mathcal{B} = \phi \},
 \end{equation}
where \(\lambda_{\mathcal{A}:\mathcal{B}}\) represents the maximum Schmidt coefficients of \(N\)-party state \(|\psi_N\rangle\) in any bipartition \(\mathcal{A}:\mathcal{B}\) and the maximization is performed over all possible bipartitions of \(|\psi_N\rangle\). This simplification helps us to compute the GGM in arbitrary dimensions for an arbitrary number of parties.

{\it  Theorem 1. GGM of an arbitrary pure \(N\)-qubit state reaches its  maximal value only when all single-site density matrices are  maximally mixed. }

\begin{proof}
If an \(N\)-qubit state has maximal GGM, i.e., \(\frac{1}{2}\), it means that \(\frac{1}{2}\) is the maximum eigenvalue of some local density matrix and no eigenvalue of any local density matrix is more than \(1/2\). However, since in GGM, one is required to maximize all the eigenvalues of all reduced density matrices, it is not possible that one eigenvalue of any single-site density matrix is more than \(1/2\). The only possibility is that all the single-site density matrices are the same and they all have eigenvalues \(1/2\). 

 If its largest eigenvalue is at most \(1/2\), and the two eigenvalues sum to unity, both eigenvalues must equal \(1/2\).
 (\(\det(\rho_i) = x (1 - x) - |r|^2 =1/4\), \(x\) and \(r\) being the diagonal and off diagonal entries respectively. ) Consequently, \(\rho_{i} =I/2\) or equivalently \(x=1/2\) and \(r=0\). 

\end{proof}

%


{\it Remark 1.} The converse is not true except for three-qubit states. For example, there are multipartite states like \(|\psi^+\rangle^{\otimes N}\) whose single-site local density matrices are maximally mixed, but whose GGM vanishes. 

{\it Corollary. An \(N\)-qubit pure state has maximal GGM only when local density matrices other than single-site density matrices are of any rank having a maximal eigenvalue bounded above by \(\frac{1}{2}\).  }

\begin{proof}
    Let us consider any local density matrix of \(k\)-parties of an \(N\)-party pure state having eigenvalues \(\lambda_1, \ldots, \lambda_{2^k}\) in decreasing order. If GGM  is \(1/2\), it implies that \(\lambda_1 \leq \frac{1}{2}\) and \(\sum_{i\geq 2} \lambda_{i} \geq \frac{1}{2}\).

\end{proof}


{\it Theorem 2.} GGM of a class of pure N-qudit states achieves its maximal value only when all single-site density matrices are maximally mixed.  

\begin{proof}
    Since the sum of eigenvalues of the single-site density matrices is unity, the largest eigenvalue is at least \(1/d\), implying \(\mathcal{G}(|\psi\rangle) \leq 1-1/d\). It is attained by a multi-qudit Greenberger Horne Zeilinger ~\cite{Greenberger2007}(GHZ)-like state, \(|GHZ^d\rangle = \frac{1}{\sqrt{d}}(\sum_{k=0}^{d-1}|k\rangle^{\otimes N})\) and hence \(\max[\mathcal{G}(|\psi\rangle)] = 1-1/d\). As in the qubit case, the maximum is achieved by states whose maximum eigenvalue across all bipartitions, including the single-site partition, is \(1/d\). In the case of single-site density matrix which is a valid state, the only option is that the eigenvalues are all equal and they are \(1/d\). If this is not the case, i.e., one of the \(\lambda_i <1/d\), the sum cannot be unity. 
    
\end{proof}

Like three-qubits, it is also necessary and sufficient for three-qudits. 

Let us now ask the following question: Can the maximum value of GGM  be achieved by a class of mixed states? 
We answer this question affirmatively although unlike bipartite states~\cite{Li12}, the construction presented in the next section is not unique. 

\section{Mixed  maximal genuine multipartite entangled states}
\label{sec:GMEmixed}

Before presenting that, let us define the GGM for a mixed state \cite{GGMmixed1, GGmmixed2} as 
\begin{eqnarray}
\mathcal{G} (\rho) = \min_{p_i, |\psi_i\rangle} \sum_i p_i \mathcal{G} (|\psi_i\rangle \langle \psi_i|),
\end{eqnarray}
where the minimization is performed over all pure state decompositions. 

Let us consider a class of three-party mixed states of the form,  
\begin{eqnarray}
    \rho &=&   p P\left[\frac{|000\rangle + |111\rangle}{\sqrt{2}}\right] + (1-p) P\left[\frac{|002\rangle + |113\rangle}{\sqrt{2}}\right] \nonumber \\
    &\equiv& p P[|\psi_1\rangle] + (1-p) P[|\psi_2\rangle]
    ,
    \label{eq:GGM2}
\end{eqnarray}
where \(p \in [0,1]\), and \(P[|\psi_i\rangle] = |\psi_i\rangle \langle \psi_i|\) (\(i=1,2\)) and we now prove that it possesses a maximal GGM. 

In the extreme cases of \(p=0\) and \(p=1\),  the state is pure and its GGM can be shown to be \(1/2\) since eigenvalues of its single site density matrices for first and the second parties are  \(\{1/2, 1/2\}\). Note, however, that in this case, although eigenvalues of third party are \(\{0, 0, 1/2, 1/2\}\), the local density matrix is not maximally mixed.

Let us now show that  \(\rho\) has maximal GGM for all values of \(p\). For that, we first note that any pure state in the support can be written as \(|\psi\rangle = a |\psi_1\rangle + b|\psi_2\rangle = \frac{1}{\sqrt{2}}(|00u\rangle + |11v\rangle)\) where \(u= a |0\rangle + b |2\rangle \) and \(v= a |1\rangle + b |3\rangle \) with the normalization\(|a|^2 + |b|^2 =1\). It is clearly of the form of GHZ state upto local unitary which has maximal GGM. Any pure state decomposition of \(\rho\) has to use  the states only from the span. Since each such  pure state of GHZ-like state has maximal GGM, the average of each decomposition including the minimum gives the GGM to be \(1/2\). Note that just like in bipartite systems\cite{Li12}, the mixed maximally GGM states exist in \(2\otimes 2\otimes 4\). It possibly cannot exist in \(2\otimes 2\otimes 2\). 

{\it Remark 2.} Unlike bipartite case ~\cite{Li12}, this is not a unique mixed state. For example, if one replaces \(|\psi_2\rangle\) by \((|012\rangle + |103\rangle)/\sqrt{2}\), then  \(\rho\) also has maximal GGM. We will now prove when \(\rho\) can have maximal GGM. 


{\it Theorem 3. \(\rho\) has maximal GGM if and only if every pure state in its support has maximal GGM.}
\begin{proof}
    The if-part follows the way we prove  the above examples which relies on decompositions staying in the support. 
    To prove only-if part, we assume that there exists a pure state in its support whose GGM is less than maximal GGM. If this is the case, we will show that \(\rho\) cannot have maximal GGM. 
    In order to show that let \(|\phi\rangle\) be any state in the support of \(\rho\) such that \(\mathcal{G}(|\phi\rangle) < \mathcal{G}_{\max}\), where \(\mathcal{G}_{\max}\) is the maximal GGM for a given dimension.
     With $q>0$, the smallest nonvanishing eigenvalue of
$\rho$ and $\Pi$ the projector onto its support, $\rho\ge q\Pi\ge qP[\phi]$. Hence, 
\(\sigma= \rho-qP[|\phi\rangle]\geq 0\) with normalization \(1-q\). Writing \(\sigma\) in the spectral decomposition, \(\sigma = \sum_j s_jP[|\eta_j\rangle]\ge0\), we get \(\rho = \sigma + q P[|\phi\rangle]\) with $\sum_j s_j=1-q$. 
Since $\mathcal{G}(\rho)\le q\,\mathcal{G}(|\phi\rangle)+(1-q)\mathcal{G}_{\max}<\mathcal{G}_{\max}$, and hence the proof.
       
\end{proof}

Note that since the above theorem concerns about every pure state in the support of the mixed state, it excludes the mixed state constructed by the  mixtures of \(|GHZ^{\pm}\rangle = \frac{1}{\sqrt{2}}(|000\rangle \pm |111\rangle)\) which has vanishing GGM although both  \(|GHZ^{\pm}\rangle\) have maximal GGM.

In a similar fashion, one can easily write the N-party mixed state which has maximal GGM,  given by 
\begin{eqnarray}
    \rho &=&   p P\left[\frac{|00\ldots 0\rangle + |11\ldots 1\rangle}{\sqrt{2}}\right] \nonumber\\
    &+& (1-p) P\left[\frac{|00\ldots 02\rangle + |11\ldots 13\rangle}{\sqrt{2}}\right].
    \label{eq:GGM2N}
\end{eqnarray}
The proof is similar to the  three-party described above as the decomposition of \(\rho\) has to stay in the span and every such pure state has GGM maximum. 




Beyond two-dimensional domain, one can extend this mixed maximally genuine multipartite entangled state in \(2\otimes \ldots 2\otimes 2d\)  dimension as 
\begin{eqnarray}
   \rho_{2d} = \sum_{i=0}^{d-1} p_i P\left [\frac{|00\ldots (2i)\rangle + |11 \ldots (2i+1)\rangle}{\sqrt{2}}\right]. 
   \label{eq:GGM2dN}
\end{eqnarray}
In  dimension \(d^{\otimes N-1} \otimes d^{2}\), the above state reads as 
 \(\rho_{d} = \sum_{i=0}^{d-1} p_i P[\psi_i]\),
 where 
 \(|\psi_i \rangle =
 \sum_{k=0}^{d-1} \frac{|kk\ldots (di+k)\rangle }{\sqrt{d}}\).

{\it Remark 3.} We find a  class of mixed maximally genuinely multipartite entangled states in Eqs. (\ref{eq:GGM2}), (\ref{eq:GGM2N}), and (\ref{eq:GGM2dN})   with respect to  GGM. It will be interesting to find out how to characterize all mixed states with maximal GME, and whether the same states remain maximal under other measures. 

{\it Remark 4.} Suppose one considers the pure states having maximal GGM are influenced by some noise models and  the mixed states with maximal GGM disturbed by the same noise models. It will be interesting to determine whether both the states are equally robust against noise in terms of sustaining genuine multipartite entanglement. 

{\it Remark 5.} Any relation with highly entangled subspace, i.e., maximal GGM subspace, thereby connecting to error correcting codes~\cite{Gour07,  Rafalentsubspace,Huber2020quantumcodesof} can be an interesting step forward.  

\section{Concluding remarks}

We showed that both pure and mixed multiqudit states can have maximal genuine multipartite entanglement (GME) when measured via the notion of geometry and by convex-roof extension. This leads to several questions --  (1) how  can one characterize all the classes of mixed states having maximum GGM? (2) If one changes the measure, do the same class of states attain the maximal value or not? It will also be interesting to investigate  whether both pure and mixed maximally GME states can provide the same efficiency for different quantum protocols. In the case of pure states, we already know that the GHZ and cluster states both have the same amount of GME in terms of generalized geometric measure (GGM) but can perform differently in different protocols like one-way quantum computation. Given a quantum information protocol, finding the hierarchy among these classes of maximal GGM  states, both pure and mixed states, can be thought provoking.

\acknowledgements

We acknowledge support from the project entitled ``Technology Vertical - Quantum Communication'' under the National Quantum Mission of the Department of Science and Technology (DST)  (Sanction Order No. DST/QTC/NQM/QComm/$2024/2$ (G)), Government of India. The Author used Claude Opus 5.6  for editing.

\bibliography{reference.bib}

\end{document}